\documentclass[journal,10pt]{IEEEtran}
\renewcommand{\baselinestretch}{0.99}
\usepackage{hyperref}
\usepackage{cite}
\usepackage{amsmath,amsthm,amssymb,amsfonts,steinmetz}
\usepackage{graphicx,flushend}

\def\BibTeX{{\rm B\kern-.05em{\sc i\kern-.025em b}\kern-.08em
    T\kern-.1667em\lower.7ex\hbox{E}\kern-.125emX}}

\usepackage{tikz}
\usetikzlibrary{calc}
\makeatletter
\newcommand{\gettikzxy}[3]{%
  \tikz@scan@one@point\pgfutil@firstofone#1\relax
  \edef#2{\the\pgf@x}%
  \edef#3{\the\pgf@y}%
}
\makeatother

\usepackage{comment}
\usepackage{algorithm,algorithmic}

\usepackage{subcaption}

\renewcommand{\a}{\mathbf{a}}

\newcommand{\g}{\mathbf{g}}
\newcommand{\h}{\mathbf{h}}

\renewcommand{\j}{\mathbf{j}}

\newcommand{\n}{\mathbf{n}}

\newcommand{\p}{\mathbf{p}}

\renewcommand{\r}{\mathbf{r}}
\newcommand{\s}{\mathbf{s}}

\renewcommand{\u}{\mathbf{u}}
\renewcommand{\v}{\mathbf{v}}
\newcommand{\w}{\mathbf{w}}

\newcommand{\y}{\mathbf{y}}

\newcommand{\A}{\mathbf{A}}
\newcommand{\B}{\mathbf{B}}
\newcommand{\C}{\mathbf{C}}
\newcommand{\D}{\mathbf{D}}

\newcommand{\G}{\mathbf{G}}

\newcommand{\I}{\mathbf{I}}
\newcommand{\J}{\mathbf{J}}

\renewcommand{\S}{\mathbf{S}}
\newcommand{\T}{\mathbf{T}}

\newcommand{\Compl}{\mbox{$\mathbb{C}$}}

\newcommand{\argmax}{\operatornamewithlimits{argmax}}

\renewcommand{\Im}{\mathrm{Im}}

\renewcommand{\Re}{\mathrm{Re}}

\DeclareMathAlphabet\mathbfcal{OMS}{cmsy}{b}{n}

\begin{document}
\title{\fontsize{23.3pt}{24pt}\selectfont Joint Localization, Synchronization, and Mapping with Distributed Noncoherent Reception}

\author{\IEEEauthorblockN{
Ioannis Gavras$^1$ and George C. Alexandropoulos$^{1,2}$ 
} 
\\
\IEEEauthorblockA{$^1$Department of Informatics and Telecommunications, National and Kapodistrian University of Athens, Greece}
\IEEEauthorblockA{$^2$Department of Electrical and Computer Engineering, University of Illinois Chicago, USA}
\\
\IEEEauthorblockA{emails: \{giannisgav, alexandg\}@di.uoa.gr}
\vspace{-1cm}
\thanks{This work has been supported by the SNS JU project 6G-DISAC under the EU's Horizon Europe research and innovation programme under Grant Agreement number 101139130.
%This work has been supported by the SNS JU projects TERRAMETA and 6G-DISAC under the EU's Horizon Europe research and innovation programme under Grant Agreement numbers 101097101 and 101139130, respectively. TERRAMETA also includes top-up funding by UKRI under the UK government's Horizon Europe funding guarantee.
}}

\maketitle
\begin{abstract}
In this paper, a novel estimation framework for joint localization, synchronization, and mapping with distributed wideband multi-antenna Receivers (RXs) is presented. Focusing on unknown reception-dependent carrier-phase offsets necessitating noncoherent processing, tractable Cramér–Rao bounds for user/reflector position accuracy are derived. Building on a compact observation model, we formulate a profiled maximum-likelihood objective eliminating linear channel coefficients, and present a low complexity multi-stage estimator that combines coarse acquisition with alternating refinement over geometry and synchronization parameters. The coherent reception model is recovered as a special case when a common phase offset is present, indicating the way synchronization quality governs the transition from coherent to noncoherent performance. Numerical results investigate the localization and synchronization accuracy of the proposed estimator, exploring the impact of bandwidth, signal-to-noise ratio, and RX phase/clock synchronization errors on the coherent-to-noncoherent performance transition.
\end{abstract}

\vspace{-0.1cm}

\section{Introduction}
Perceptive and context-aware wireless networking is expected to make localization and environmental mapping key functionalities of 6G systems~\cite{chen2023riss}. Within this vision, distributed Multiple Input Multiple Output (MIMO) architectures, such as coordinated multi-point~\cite{alexandropoulos2016advanced} and cell-free deployments \cite{interdonato2019ubiquitous}, provide a natural platform for network-wide sensing and positioning by exploiting geographically separated transceivers~\cite{shen2010wideband2}. Compared with co-located arrays, such architectures expand the effective sensing region and offer multi-view observations that improve spatial diversity. As a result, distributed Integrated Sensing and Communications (ISAC) has recently emerged as an important research direction, supported by the prospect of dense infrastructures with sensing, processing, and coordination capabilities, as well as by ongoing 3GPP efforts on integrated sensing and NR positioning support~\cite{6G-DISAC_mag,3gpp_tr_22837,3gpp_tr_38855}. However, a key practical challenge in these systems is inter-node synchronization. Coherent processing can substantially improve localization, but requires tight carrier-phase alignment across Receivers (RXs), which is difficult to sustain in distributed deployments~\cite{godrich2010mimo}. Noncoherent operation is more robust, but typically sacrifices localization information. The issue is even more pronounced in dense networks, where performance is strongly geometry dependent and residual clock offsets, phase mismatches, and timing skews further complicate design and estimation~\cite{keskin2022optimal_spatial}. 

%A key practical challenge in these systems is inter-node synchronization. While coherent processing can provide substantial localization gains, it requires tight carrier-phase alignment across receivers, which is difficult to maintain in distributed deployments~\cite{godrich2010mimo}. Noncoherent operation is more robust to synchronization imperfections, but it generally sacrifices part of the available localization information. The challenge becomes even more pronounced in dense networks, where performance is strongly affected by geometry, and where residual clock offsets, and phase mismatches, and timing skews further complicate both system design and parameter estimation~\cite{yang2011phase_sync_mimo_radar,keskin2022optimal_spatial}.

The open technical literature on coherent and noncoherent distributed MIMO has addressed fundamental performance bounds, cooperative processing, and sensing-oriented design. Foundational works derived Cramér–Rao (CRB) characterization for distributed localization and clarified the roles of bandwidth, carrier phase, and network geometry under coherent operation~\cite{godrich2010mimo,zabini2024fundamental}. Other studies developed distributed fusion and joint detection/localization architectures for cooperative sensing~\cite{wang2025devicefree,lai2024jdl}. More recently, research has focused on beamforming and signaling design for distributed ISAC, together with joint localization-synchronization methods and analyses of synchronization impairments in practical wideband systems~\cite{han2025noncoherent_beamforming,fascista2024jlsm,han2025sync_phasenoise_disac}. 
Nevertheless, a joint estimator for noncoherent distributed MIMO that jointly addresses localization and mapping in the presence of synchronization errors has not yet been established.

Motivated by these observations, this paper develops a joint estimation framework for wideband noncoherent distributed MIMO, where multiple geographically separated RXs cooperate to localize a single-antenna UE and map surrounding scattering points in the presence of time and phase asynchronism. We derive the CRB for the positioning parameters and the corresponding localization error bound, while recovering coherent reception as a special case where a common global RX phase offset is present. Based on this analysis, we develop a low complexity Maximum Likelihood (ML) estimator that combines coarse parameter acquisition with alternating refinement. Numerical results demonstrate the localization and synchronization performance of the proposed estimator and quantify the impact of bandwidth, Signal-to-Noise Ratio (SNR), and clock/phase synchronization errors on the transition from coherent to noncoherent operation.

\section{System and Channel Models}\label{Sec: system}
We consider a wireless system setup comprising \(M\) multi-antenna RX nodes forming a distributed MIMO array, tasked with localizing a single-antenna UE and mapping the \(G\) nearby reflecting targets, modeled as Scattering Points (SPs). The RXs are assumed unsynchronized with the UE in time and frequency, and the system operates under noncoherent reception~\cite{godrich2010mimo}, i.e., each RX is affected by an unknown phase offset.\footnote{Under noncoherent reception, each RX is not phase-synchronized with the UE, so the received signals are not phase-aligned. Hence, although multiple RXs still provide spatial diversity, the full constructive combining gain attainable under coherent reception is lost~\cite{yang2011phase_sync_mimo_radar}.} All RXs are connected to a Central Processing Unit (CPU), where joint localization and synchronization is performed.

The UE transmits \(T\) OFDM pilot symbols over \(K\) SubCarriers (SCs) within each channel coherence block. The pilot matrix is denoted by \(\S\in\mathbb{C}^{K\times T}\), where the \(k\)-th row \(\s_k\triangleq[\S]_{k,:}\), \(k=1,\ldots,K\), satisfies \(\mathbb{E}\{\|\s_k\|^2\}=T\). Each RX employs a Uniform Linear Array (ULA) with \(N\) antennas, assuming half-wavelength spacing, and connected to a single RF chain. The frequency-flat analog combiner at the $m$-th RX is modeled by \(\w_m\in\Compl^{N\times1}\), whose entries satisfy \(|[\w_m]_i|=1/\sqrt{N}\), \(\forall i\). Finally, to ensure feasibility of localizing both the UE and the SPs, we assume \(G+1<M\).

\vspace{-0.5cm}
\subsection{Received Signal and Channel Model}
Under far-field propagation, the \(T\)-dimensional complex-valued signal observed after analog combining at the $m$-th RX on the $k$-th SC is
\begin{align}\label{eq: signal}
    \y_{m,k}\triangleq \sqrt{P}\w_m^{\rm H}\h_{m,k}\s_k+\n_{m,k},
\end{align}
where \(P\) is the UE transmit power and \(\n_{m,k}\triangleq[n_{m,k}(1),\ldots,n_{m,k}(T)]\in\Compl^{1\times T}\) is the Additive White Gaussian Noise (AWGN) with \(n_{m,k}(t)\sim\mathcal{CN}(0,\sigma^2)\). The end-to-end channel \(\h_{m,k}\in\Compl^{N\times1}\), including both Line-of-Sight (LoS) and non-LoS components due to the SPs, is modeled as
\begin{align}\label{eq: channel}
    \h_{m,k}\triangleq \sum_{g=0}^G a_{m,g}e^{\jmath(\psi_m-2\pi f_k\tau_{m,g})}\a_{\rm RX}(\theta_{m,g}),
\end{align}
where \(f_k\triangleq f_c+\left(k-\frac{K+1}{2}\right)\Delta f\) is the \(k\)-th SC frequency, with \(f_c\) the carrier frequency and \(\Delta f\) the SC spacing. Moreover, \(\a_{\rm RX}(\cdot)\in\Compl^{N\times1}\) denotes the RX steering vector, while \(a_{m,g}\), \(\tau_{m,g}\), \(\theta_{m,g}\), and \(\psi_m\) represent the complex gain, propagation delay, azimuth Angle of Arrival (AoA) of the \((m,g)\)-th path, and the phase offset of the $m$-th RX\footnote{When coherent combining is considered, a common global phase offset \(\psi=\psi_1=\ldots=\psi_M\) is assumed across all RXs.}, respectively~\cite{fascista2024jlsm}. Here, \(g=0\) corresponds to the LoS path and \(g>0\) to the non-LoS paths associated with the SPs.

We adopt a two-Dimensional (2D) Cartesian geometry in which the $m$-th RX is located at \(\r_m=[r_{x,m},r_{y,m}]\) and oriented by \(\zeta_m\in[0,2\pi)\), while the UE and the \(g\)-th SP are modeled as point sources positioned at \(\p_g=[p_{x,g},p_{y,g}]\), \(g=0,\ldots,G\). Under the far-field assumption, the RX steering vector in~\eqref{eq: channel} is $\a_{\rm RX}(\theta_{m,g})\triangleq\big[1,\ldots,e^{\jmath\pi(N-1)\sin(\theta_{m,g})}\big]^{\rm T},$ where $\theta_{m,g}\triangleq \operatorname{atan2}\big([\p_g-\r_m]_2,[\p_g-\r_m]_1\big)-\zeta_m,$ with \(\operatorname{atan2}(\cdot,\cdot)\) denoting the four-quadrant inverse tangent. The corresponding propagation delays are
\begin{align}
    \tau_{m,g}\triangleq
    \begin{cases}
        \|\p_0-\r_m\|/c+\Delta t, & g=0,\\
        \left(\|\p_0-\p_g\|+\|\p_g-\r_m\|\right)/c+\Delta t, & g>0,
    \end{cases}
\end{align}
where \(c\) denotes the speed of light and \(\Delta t\) is the clock offset, measured in seconds, between the RXs and the unsynchronized UE. Finally, the channel attenuation gains are modeled as
\begin{align}
    a_{m,g}\triangleq
    \begin{cases}
        \lambda/(4\pi\|\p_0-\r_m\|), & g=0,\\
        \beta_g\lambda^2/\left(16\pi^2(\|\p_0-\p_g\|\|\p_{g}-\r_m\|)\right), & g>0,
    \end{cases}
\end{align}
where \(\lambda\) is the carrier wavelength and \(\beta_g\) is the complex reflection coefficient of the \(g\)-th SP, with \(|\beta_g|\leq 1\).

%\section{Robust Signaling for Distributed Sensing}\label{Sec: 3}
\section{Estimation Bounds and Proposed Estimator}\label{Sec: 3}
In this section, we characterize the estimation error bounds of the considered distributed MIMO sensing system and then develop a low complexity ML estimator for joint localization, synchronization, and mapping. Specifically, we first derive the log-likelihood function with respect to the unknown parameters, and then propose a three-stage estimator that combines coarse parameter acquisition with alternating refinement.

\subsection{Estimation Error Analysis for Noncoherent Processing}\label{sec: CRB_sec}
For joint UE/SP localization, and time-phase synchronization, define the channel-parameter vector\footnote{Based on the channel model in~\eqref{eq: channel}, we collect the relevant channel parameters into the vector definitions: $\p\triangleq[\p_0^{\rm T},\ldots,\p_G^{\rm T}]^{\rm T}\in\mathbb{R}^{2(G+1)\times 1}$, $\boldsymbol{\theta} \triangleq [\theta_{1,0},\theta_{1,1},\ldots,\theta_{M,G}]^{\rm T}\in\mathbb{R}^{M(G+1)\times 1}$, $\boldsymbol{\tau}\triangleq[\tau_{1,0},\tau_{1,1},\ldots,\tau_{M,G}]^{\rm T}\in\mathbb{R}^{M(G+1)\times 1}$, $\boldsymbol{\beta}_R\triangleq[\Re\{\beta_{1}\},\ldots,\Re\{\beta_{G}\}]^{\rm T}\in\mathbb{R}^{G\times 1}$, $\boldsymbol{\beta}_I\triangleq[\Im\{\beta_{1}\},\ldots,\Im\{\beta_{G}\}]^{\rm T}\in\mathbb{R}^{G\times 1}$, $\boldsymbol{a}_R\triangleq[\Re\{a_{1,0}\},\Re\{a_{1,1}\},\ldots,\Re\{a_{M,G}\}]^{\rm T}\in\mathbb{R}^{M(G+1)\times 1}$, $\boldsymbol{a}_I\triangleq[\Im\{a_{1,0}\},\Im\{a_{1,1}\},\ldots,\Im\{a_{M,G}\}]^{\rm T}\in\mathbb{R}^{M(G+1)\times 1}$, and $\boldsymbol{\psi}\triangleq[\psi_1,\ldots,\psi_M]^{\rm T}\in\mathbb{R}^{M\times 1}$. Under coherent reception, \(\boldsymbol{\psi}\) reduces to a scalar \(\psi\), since all RXs share a common phase offset.} \(\boldsymbol{\eta}\triangleq[\boldsymbol{\theta},\boldsymbol{\tau},\boldsymbol{\psi},\boldsymbol{a}_R,\boldsymbol{a}_I]^{\rm T}\in\mathbb{R}^{D\times1}\), with \(D\triangleq4MG+5M\), and the positioning-parameter vector \(\boldsymbol{\xi}\triangleq[\boldsymbol{\xi}_i,\boldsymbol{\xi}_n]^{\rm T}\in\mathbb{R}^{\widetilde{D}\times1}\), with \(\widetilde{D}\triangleq4G+M+3\), where \(\boldsymbol{\xi}_i=[\p,\Delta t,\boldsymbol{\psi}]\) contains the parameters of interest and \(\boldsymbol{\xi}_n=[\boldsymbol{\beta}_R,\boldsymbol{\beta}_I]\) the nuisance parameters. Let \(\widetilde{\J}\in\mathbb{R}^{\widetilde{D}\times\widetilde{D}}\) denote the Fisher Information Matrix (FIM) associated with \(\boldsymbol{\xi}\), which lower-bounds the covariance of any unbiased estimator under correct detection and association of all propagation components~\cite{fascista2024jlsm}. From~\eqref{eq: signal}, the received signal at the $m$-th RX on the $k$-th SC is a circularly symmetric complex Gaussian vector with mean \(\mathbb{E}[\y_{m,k}]=\sqrt{P}\w_m^{\rm H}\h_{m,k}s_k\) and variance \(\mathbb{E}[(\y_{m,k}-\mathbb{E}[\y_{m,k}])(\y_{m,k}-\mathbb{E}[\y_{m,k}])^{\rm H}]=\sigma^2\). Assuming independent and identical noise statistics across all \(M\) RXs and \(K\) SCs, the FIM with respect to \(\boldsymbol{\xi}\) is given by:

\vspace{-0.5cm}
\begin{align}\label{eq: FIM}
    \widetilde{\J}\triangleq\sum_{m=1}^M\sum_{k=1}^K\T^{\rm T}\J_{m,k}\T,
\end{align}
where \(\mathbf{T} \in \mathbb{R}^{D\times\widetilde{D}}\) is the Jacobian transformation matrix that maps the channel parameter vector \(\boldsymbol{\eta}\) to the parameter vector \(\boldsymbol{\xi}\), having the entries $[\T]_{i,j}=\partial[{\boldsymbol{\eta}}]_i/\partial[\boldsymbol{\xi}]_j$ $\forall i,j$. Each \((i,j)\)-th element of each local channel FIM \(\mathbf{J}_{m,k} \in \mathbb{R}^{D\times D}\) with respect to \(\boldsymbol{\eta}\) can be expressed as follows:
\begin{align}\label{eq: J_m,k}
    [\J_{m,k}]_{i,j}\triangleq\frac{2TP}{\sigma^2}\Re\left\{\frac{\partial \mathbf{h}_{m,k}^{\rm H}}{\partial[\boldsymbol{\eta}]_i}\mathbf{w}_m\mathbf{w}_m^{\rm H}\frac{\partial\mathbf{h}_{m,k}}{\partial[\boldsymbol{\eta}]_j}\right\}.
\end{align}

The FIM $\widetilde{\J}$ in~\eqref{eq: FIM} can be partitioned into the parameters of interest in \(\boldsymbol{\xi}_i\) and nuisance parameters \(\boldsymbol{\xi}_n\)  via the submatrices:
\(\widetilde{\mathbf{J}}_{ii} \triangleq [\widetilde{\mathbf{J}}]_{1:D_p,\,1:D_p}\),
\(\widetilde{\mathbf{J}}_{nn} \triangleq [\widetilde{\mathbf{J}}]_{D_p+1:\widetilde{D},\,D_p+1:\widetilde{D}}\),
\(\widetilde{\mathbf{J}}_{in} \triangleq [\widetilde{\mathbf{J}}]_{1:D_p,\,D_p+1:\widetilde{D}}\), with
\(D_p \triangleq 2G+M+3\) and it can be written in block form as in~\cite{shen2010wideband2}. Using the Schur complement, the Equivalent FIM (EFIM) for the parameters of interest is \(\widetilde{\J}_{\rm e}\triangleq\widetilde{\J}_{ii}-\widetilde{\J}_{in}\widetilde{\J}_{nn}^{-1}\widetilde{\J}_{in}^{\rm T}\).
Leveraging the EFIM, the Position Error Bound (PEB) for UE and SP localization is defined as
\begin{align}\label{eq: EFIM_PEB}
    {\rm PEB}\triangleq
    \sqrt{{\rm Tr}\!\left\{\big[\widetilde{\J}_{\rm e}^{-1}\big]_{1:2(G+1),\,1:2(G+1)}\right\}}.
\end{align}
The PEB will be used in the sequel to assess the localization and mapping performance of the proposed estimator.

%Although only the position-related bound is derived below, iterative refinement over all parameters of interest, including the synchronization ones, further improves positioning/mapping accuracy.

%We focus on noncoherent reception, where each RX is subject to an unknown phase offset \(\psi_m\), \(\forall m\), that must be estimated jointly with the UE/SP positions, and the clock offset \(\Delta t\).

\subsection{Compact Observation Model at the CPU}
Starting from the per-SC signal model in~\eqref{eq: signal} and the parametric channel model in~\eqref{eq: channel}, we derive a compact linear observation model at the CPU. After pilot removal, define \(y_{m,k}\triangleq \y_{m,k}\s_k^{\rm H}/\sqrt{T}\in\Compl\), \(\forall m,k\), and stack the \(K\) SC observations of the $m$-th RX as \(\y_m\triangleq[y_{m,1},\ldots,y_{m,K}]^{\rm T}\in\Compl^{K\times1}\). For the \((m,g)\)-th path, the effective steering vector is defined as
\begin{equation}\label{eq:g_mg_def}
    \g_{m,g}(\p_g,\Delta t)\triangleq
    \begin{bmatrix}
        e^{-j2\pi f_1\tau_{m,g}}\w_m^{\rm H}\a_{\rm RX}(\theta_{m,g})\\
        \vdots\\
        e^{-j2\pi f_K\tau_{m,g}}\w_m^{\rm H}\a_{\rm RX}(\theta_{m,g})
    \end{bmatrix}\in\mathbb{C}^{K\times1},
\end{equation}
and, under the distance-based amplitude model of Sec.~\ref{Sec: system}, the complex path gain is written as \(\gamma_{m,g}\triangleq a_{m,g}e^{j\psi_m}\). Stacking all RX observations yields \(\widetilde{\y}\triangleq[\y_1^{\rm T},\ldots,\y_M^{\rm T}]^{\rm T}\in\Compl^{MK\times1}\), while the path gains are collected in \(\boldsymbol{\gamma}\triangleq[\gamma_{1,0},\ldots,\gamma_{M,0},\gamma_{1,1},\ldots,\gamma_{M,G}]^{\rm T}\in\mathbb{C}^{M(G+1)\times1}\). Equivalently,
\(\boldsymbol{\gamma}=\D(\boldsymbol{\psi})\B(\p)(\boldsymbol{1}_{M\times1}\otimes\I_{G+1})\boldsymbol{\beta}\),
where
\begin{align}\nonumber
    &\D(\boldsymbol{\psi})\triangleq \operatorname{blkdiag}\{e^{\jmath\psi_1}\I_{G+1},\ldots,e^{\jmath\psi_M}\I_{G+1}\},\\\nonumber
    &\B(\p)\triangleq \operatorname{blkdiag}\{\B_1(\p),\ldots,\B_M(\p)\},\\\nonumber
    &\B_m(\p)\triangleq \operatorname{diag}\{\a_m(\p)\},
\end{align}
with \(\a_m(\p)\triangleq[a_{m,0}^{\rm geom},\ldots,a_{m,G}^{\rm geom}]^{\rm T}\in\mathbb{R}^{(G+1)\times1}\) and \(\boldsymbol{\beta}\triangleq[1,\beta_1,\ldots,\beta_G]^{\rm T}\in\Compl^{(G+1)\times1}\). Here, \(a_{m,g}^{\rm geom}\) denotes the geometric attenuation term defined in Sec.~\ref{Sec: system}, excluding the reflection coefficient, such that \(a_{m,g}=\beta_g a_{m,g}^{\rm geom}\). Next, define
\begin{align}\label{eq: steer_matrix}
    \A(\p,\Delta t)\triangleq \operatorname{blkdiag}\{\G_1(\p,\Delta t),\ldots,\G_M(\p,\Delta t)\},
\end{align}
where \(\G_m(\p,\Delta t)\triangleq[\g_{m,0}(\p_0,\Delta t),\ldots,\g_{m,G}(\p_G,\Delta t)]\in\Compl^{K\times(G+1)}\). The global observation model is then
\(\widetilde{\y}=\sqrt{P}\A(\p,\Delta t)\boldsymbol{\gamma}+\widetilde{\n}\),
where $\widetilde{\n}$ is the AWGN vector from \eqref{eq: signal}, $\forall m,k$, reordered accordingly. In the sequel, this model is used to derive the ML function for joint estimation of the stacked position vector \(\p\), the clock bias \(\Delta t\), and the phase-offset vector \(\boldsymbol{\psi}\).

\subsection{ML Objective Function}
For a fixed triad \((\p,\Delta t,\boldsymbol{\psi})\), the global observation \(\widetilde{\y}\) is a linear Gaussian function of \(\boldsymbol{\beta}\). Following~\cite{myung2003tutorial}, we define
\(\boldsymbol{\Phi}(\p,\Delta t,\boldsymbol{\psi})\triangleq\A(\p,\Delta t)\D(\boldsymbol{\psi})\B(\p)(\boldsymbol{1}_{M\times1}\otimes\I_{G+1})\),
and the conditional log-likelihood is then
\begin{equation}\label{eq: log_ML}
    \log p(\widetilde{\y}\mid \p,\Delta t,\boldsymbol{\psi})
    =-\frac{1}{\sigma^2}\left\|
        \widetilde{\y}-\sqrt{P}\,\boldsymbol{\Phi}(\p,\Delta t,\boldsymbol{\psi})\boldsymbol{\beta}
      \right\|^2.
\end{equation}
From \eqref{eq: log_ML} it is evident that the ML estimate of \(\boldsymbol{\beta}\) is the Least Squares (LS) solution $\widehat{\boldsymbol{\beta}}(\p,\Delta t,\boldsymbol{\psi})
    =\frac{1}{\sqrt{P}}\bigl(\boldsymbol{\Phi}^{\rm H}\boldsymbol{\Phi}\bigr)^{-1}\boldsymbol{\Phi}^{\rm H}\widetilde{\y}$, where \(\boldsymbol{\Phi}\equiv\boldsymbol{\Phi}(\p,\Delta t,\boldsymbol{\psi})\). Substituting $\widehat{\boldsymbol{\beta}}$ into~\eqref{eq: log_ML} yields the profiled log-likelihood
\begin{equation}\label{eq:L_profiled}
    \mathcal{L}(\p,\Delta t,\boldsymbol{\psi})
    \triangleq
    \log p(\widetilde{\y}\mid \p,\Delta t,\boldsymbol{\psi})
    \propto
    \|\mathbf{P}_{\boldsymbol{\Phi}}\widetilde{\y}\|^2,
\end{equation}
where \(\mathbf{P}_{\boldsymbol{\Phi}}\triangleq\boldsymbol{\Phi}(\boldsymbol{\Phi}^{\rm H}\boldsymbol{\Phi})^{-1}\boldsymbol{\Phi}^{\rm H}\) is the projection onto the column space of \(\boldsymbol{\Phi}\). Therefore, the joint ML estimate is
\begin{equation}\label{eq:theta_ml}
    (\widehat{\p}_{\rm ML},\widehat{\Delta t}_{\rm ML},\widehat{\boldsymbol{\psi}}_{\rm ML})
    =\argmax_{\p,\Delta t,\boldsymbol{\psi}}\mathcal{L}(\p,\Delta t,\boldsymbol{\psi}).
\end{equation}
Although \eqref{eq:theta_ml} could in principle be solved by exhaustive search over \((\p,\Delta t,\boldsymbol{\psi})\), the problem is highly nonconvex and highly dimensional, rendering brute-force search impractical. We therefore adopt a structured low complexity multistage algorithm consistent with the ML criterion in~\eqref{eq:L_profiled} and~\eqref{eq:theta_ml}.

\vspace{-0.25em}
\subsection{Parameter Estimation}\label{Sec: param_est}
We first obtain initial estimates of the UE and SP positions, clock offset, and phase offsets via a three-stage procedure. These initial values are then refined via an alternating iterative step, which performs local searches in the neighborhood of each estimate \cite{ghazalian2024joint}.
\subsubsection{UE Position and Clock Offset Estimation}\label{sec: UE_course}
Neglecting the contributions of the SPs, we retain only the LoS component for a candidate pair \((\mathbf{p}_0,\Delta t)\), construct the LoS steering vector \(\mathbf{g}_{m,0}(\mathbf{p}_0,\Delta t)\) as in~\eqref{eq:g_mg_def} and evaluate the metric
\begin{equation}
    J_{\mathrm{UE}}(\mathbf{p}_0,\Delta t)
    \triangleq \sum_{m=1}^{M} \frac{
      \bigl|
        \mathbf{g}_{m,0}^{\rm H}(\mathbf{p}_0,\Delta t)\,\y_m
      \bigr|^2
    }{
      \bigl\|
        \mathbf{g}_{m,0}(\mathbf{p}_0,\Delta t)
      \bigr\|^2
    },
\end{equation}
followed by a search over a plausible range of
$\p$ and \(\Delta t\). The resulting UE position and clock bias estimates are then obtained via a three-dimensional grid search as
\begin{equation}\label{eq: UE_init}
    \left(
      \widehat{\mathbf{p}}_{0,{(0)}},\widehat{\Delta t}_{(0)}
    \right)
    = \argmax_{\mathbf{p}_0,\Delta t} J_{\mathrm{UE}}(\mathbf{p}_0,\Delta t).
\end{equation}

\subsubsection{SP Position Estimation}\label{sec: SP_course}
Given the coarse UE position and clock-bias estimates from~\eqref{eq: UE_init}, we next localize the \(G\) SPs sequentially via a backfitting procedure. We initialize the active set as \(\mathcal{A} = \big\{\widehat{\mathbf{p}}_{0,{(0)}}\big\}\) and construct the dictionary \(\mathbf{A}_{(0)}\) according to~\eqref{eq: steer_matrix}, using only the paths associated with \(\mathcal{A}\) (i.e., the LoS component). The corresponding LS estimate of the path-gain vector is then obtained as
\begin{equation}\label{eq: gamma}
    \widehat{\boldsymbol{\gamma}}_{(0)}
    = \arg\min_{\boldsymbol{\gamma}}
      \bigl\|
        \widetilde{\mathbf{y}} - \sqrt{P}\mathbf{A}_{(0)}\boldsymbol{\gamma}
      \bigr\|^2,
\end{equation}
with the associated residual defined as  \(\mathbf{y}_{\rm res} = \widetilde{\y} - \sqrt{P}\,\mathbf{A}_{(0)}\widehat{\boldsymbol{\gamma}}_{(0)}\). For the \(g\)-th candidate position \(\mathbf{p}_g\), with \(g = 1,\ldots,G\), we then construct the corresponding SP steering vector  and evaluate the metric
\begin{equation}\label{eq: J_g}
            J_g(\p_g)
            \triangleq \sum_{m=1}^{M}
            \frac{
              \bigl|
                \mathbf{g}_{m,g}^{\rm H}\big(\p_g,\widehat{\Delta t}_{(0)}\big)\,\y_{{\rm res},m}
              \bigr|^2
            }{
              \bigl\|
                \mathbf{g}_{m,g}\big(\p_g,\widehat{\Delta t}_{(0)}\big)
              \bigr\|^2
            },
        \end{equation}
where \(\mathbf{y}_{{\rm res},m}\) denotes the portion of \(\mathbf{y}_{\rm res}\) corresponding to the $m$-th RX. An initial estimate of \(\mathbf{p}_g\) is then obtained via a 2D grid search as $\widehat{\p}_{g,{(0)}}= \arg\max_{\p_g} J_g(\p_g).$

Next, the active set is updated as \(\mathcal{A}\leftarrow\mathcal{A}\cup\{\widehat{\p}_{g,(0)}\}\), \(\A_{(0)}\) is rebuilt to include the LoS path and all SPs in \(\mathcal{A}\), and \(\widehat{\boldsymbol{\gamma}}_{(0)}\) is recomputed via~\eqref{eq: gamma}. The residual \(\y_{\rm res}\) is updated accordingly, along with~\eqref{eq: J_g} and the 2D grid search is repeated for the next SP\footnote{For the UE, SPs, and clock offset, initialization points and reduced search regions can also be obtained from coarse delay estimates based on power delay profiles \cite{shen2010wideband2}.}. After \(G\) iterations, this yields the coarse position estimates \(\widehat{\p}_{(0)}=[\widehat{\p}_{0,(0)},\ldots,\widehat{\p}_{G,(0)}]\) and the gain estimate
\(\widehat{\boldsymbol{\gamma}}_{(0)}=[\widehat{\gamma}_{1,0,(0)},\ldots,\widehat{\gamma}_{M,0,(0)},\widehat{\gamma}_{1,1,(0)},\ldots,\widehat{\gamma}_{M,G,(0)}]^{\rm T}\).

\subsubsection{Per-RX Phase Offset Estimation}
Given the geometric path-loss model in Sec.~\ref{Sec: system}, the coarse position estimates \(\widehat{\p}_{g,(0)}\), and the gain estimates \(\widehat{\gamma}_{m,g,(0)}\), \(m=1,\ldots,M\), \(g=0,\ldots,G\), we next estimate the per-RX phase-offset vector \(\boldsymbol{\psi}\). To this end, we first compute the geometric attenuation estimates \(\widehat{a}_{m,g}^{\rm geom}\), ignoring the reflection coefficients \(\beta_g\), and form the de-geometrized coefficients
\begin{equation}
    C_{m,g}\triangleq
    \frac{\widehat{\gamma}_{m,g,(0)}}{\widehat{a}_{m,g}^{\rm geom}}
    \approx \beta_g e^{j\psi_m},
\end{equation}
where \(\beta_0=1\) for the LoS path. Stacking these terms gives
\begin{equation}\label{eq: C_matrix}
    \C\triangleq
    \begin{bmatrix}
        C_{1,0} & C_{1,1} & \cdots & C_{1,G} \\
        C_{2,0} & C_{2,1} & \cdots & C_{2,G} \\
        \vdots  & \vdots  & \ddots & \vdots  \\
        C_{M,0} & C_{M,1} & \cdots & C_{M,G}
    \end{bmatrix}\in\mathbb{C}^{M\times(G+1)}.
\end{equation}
In the noise-free case, $\mathbf C$ is rank one, i.e., $\mathbf C=\mathbf u\mathbf v^{\rm T}$, with $\mathbf u=[e^{j\psi_1},\ldots,e^{j\psi_M}]^{\rm T}$ and $\mathbf v=[1,\beta_1,\ldots,\beta_G]^{\rm T}$. Hence, if $\boldsymbol{\lambda}=[\lambda_1,\ldots,\lambda_M]^{\rm T}$ is the dominant left singular vector of $\mathbf C$, we initialize $\widehat{\psi}_{m,(0)}=\arg(\lambda_m)$, $m=1,\ldots,M$. Given $\widehat{\boldsymbol{\psi}}_{(0)}$, the LS initialization of $\widehat{\boldsymbol{\beta}}_{(0)}=[1,\widehat{\beta}_{1,(0)},\ldots,\widehat{\beta}_{G,(0)}]^{\rm T}$ is $\widehat{\beta}_{g,(0)}=\frac{1}{M}\sum_{m=1}^{M} e^{-j\widehat{\psi}_{m,(0)}} C_{m,g}$, $g=1,\ldots,G.$

\begin{comment}
In the noise-free case, \(\C\) is rank one and admits the factorization \(\C=\u\v^{\rm T}\), with \(\u=[e^{j\psi_1},\ldots,e^{j\psi_M}]^{\rm T}\in\Compl^{M\times1}\) and \(\v=[1,\beta_1,\ldots,\beta_G]^{\rm T}\in\Compl^{(G+1)\times1}\). Exploiting this structure, we first compute the singular value decomposition of \(\C\) and use the dominant left singular vector \(\boldsymbol{\lambda}=[\lambda_1,\ldots,\lambda_M]^{\rm T}\) as a proxy for \(\u\), yielding the initialization
\(\widehat{\psi}_{m,(0)}=\arg(\lambda_m)\), \(m=1,\ldots,M\), and \(\widehat{\boldsymbol{\psi}}_{(0)}=[\widehat{\psi}_{1,(0)},\ldots,\widehat{\psi}_{M,(0)}]^{\rm T}\). Given \(\widehat{\boldsymbol{\psi}}_{(0)}\), the reflection coefficients \(\widehat{\boldsymbol{\beta}}_{(0)}=[1,\widehat{\beta}_{1,(0)},\ldots,\widehat{\beta}_{G,(0)}]^{\rm T}\) are initialized by LS as $ \widehat{\beta}_{g,(0)}
    =\frac{1}{M}\sum_{m=1}^{M}e^{-j\widehat{\psi}_{m,(0)}}C_{m,g},$ for $g=1,\ldots,G.$
\end{comment}

To better fit the structured model \(C_{m,g}\approx \beta_g e^{j\psi_m}\) under noise and mismatch, we refine \((\boldsymbol{\psi},\boldsymbol{\beta})\) by minimizing the weighted LS cost
\begin{equation}\label{eq:Jw_phase}
    J_{\rm w}(\boldsymbol{\psi},\boldsymbol{\beta})
    =\sum_{m=1}^{M}\sum_{g=0}^{G}
    w_{m,g}\left|C_{m,g}-\beta_g e^{j\psi_m}\right|^2,
\end{equation}
where \(w_{m,g}\ge 0\) captures the reliability of each entry; in practice, we set \(w_{m,g}=|C_{m,g}|^2\) so that stronger, higher-SNR paths have greater influence. The minimization of~\eqref{eq:Jw_phase} is performed through a few alternating updates:
\begin{align}
    &\psi_m = \arg\left(\sum_{g=0}^G w_{m,g} C_{m,g}\beta_g^*\right),\quad m=1,\ldots,M \label{eq:psi_update}\\
    &\beta_g =\frac{\sum_{m=1}^{M} w_{m,g}e^{-j\psi_m}C_{m,g}}
    {\sum_{m=1}^{M} w_{m,g}},
    \quad g=1,\ldots,G. \label{eq:beta_update}
\end{align}
Starting from \((\widehat{\boldsymbol{\psi}}_{(0)},\widehat{\boldsymbol{\beta}}_{(0)})\), a few iterations of~\eqref{eq:psi_update}--\eqref{eq:beta_update} yield phase-offset estimates \(\widehat{\boldsymbol{\psi}}_{(0)}\) that are consistent with the structured model and robust to unequal SNR across paths and RXs\footnote{Under coherent reception, the alternating weighted-LS phase update is no longer applied per RX, but globally as $\psi=\arg\!\left(\sum_{m=1}^{M}\sum_{g=0}^{G} w_{m,g}\, C_{m,g}\beta_g^{*}\right)$, with $\beta_g$ updated using the same common phase across all RXs.}.

\subsection{Alternating ML Refinement}\label{Sec: ML_refi}
Starting from $\widehat{\boldsymbol{\zeta}}_{(0)} \triangleq [\widehat{\mathbf p}_{(0)}, \widehat{\Delta t}_{(0)}, \widehat{\boldsymbol{\psi}}_{(0)}]$, the proposed method performs $I_{\max}$ alternating refinements to approximately maximize \eqref{eq:theta_ml}. At iteration $i$, it updates the LS path gains via $\mathbf A_{(i)}=\mathbf A(\widehat{\mathbf p}_{(i-1)},\widehat{\Delta t}_{(i-1)})$, estimates $\widehat{\boldsymbol{\psi}}_{(i)}$ from the dominant left singular vector of $\mathbf C_{(i)}$ with a few weighted-LS refinements, and then sequentially refines $\Delta t$ and the UE/SP positions by local neighborhood grid search. The resulting $\widehat{\boldsymbol{\zeta}}_{(I_{\max})}$ is the final estimate and can be used to initialize a local maximization of \eqref{eq: log_ML} at much lower complexity. The complete procedure is summarized in Algorithm~\ref{alg:compact_ml}.

%Starting from \(\widehat{\boldsymbol{\zeta}}_{(0)}\triangleq[\widehat{\p}_{(0)},\widehat{\Delta t}_{(0)},\widehat{\boldsymbol{\psi}}_{(0)}]\), the parameters are refined by approximately maximizing~\eqref{eq:theta_ml} through \(I_{\max}\) alternating iterations, indexed by \(i=1,\ldots,I_{\max}\). In each iteration, the path-gain vector is first updated by reconstructing \(\A_{(i)}=\A(\widehat{\p}_{(i-1)},\widehat{\Delta t}_{(i-1)})\) and solving~\eqref{eq: gamma}; the phase-offset vector is then updated from the dominant left singular vector of \(\C_{(i)}\) in~\eqref{eq: C_matrix}, followed by a few weighted-LS refinement steps based on~\eqref{eq:Jw_phase}--\eqref{eq:beta_update}; finally, the clock offset and the UE/SP positions are refined sequentially through local grid searches around their current estimates, with each candidate evaluated by reconstructing \(\A_{(i)}\), recomputing the LS gain estimate, and maximizing the corresponding criterion in $J_{\rm UE}$ or $J_{g}$. The procedure approximately increases the ML objective function and typically converges in a few iterations. The final estimate \(\widehat{\boldsymbol{\zeta}}_{(I_{\max})}\), constitutes the output of the proposed estimator and can further initialize a local maximization of~\eqref{eq: log_ML} over a small neighborhood, enabling near-exhaustive refinement at significantly lower complexity.

\begin{algorithm}[t]
\caption{Proposed Multistage ML Estimator}
\label{alg:compact_ml}
\small
\begin{algorithmic}[1]
\STATE \textbf{Inputs:} $\widetilde{\mathbf y}$, $G$, and $I_{\max}$.
\STATE Obtain $(\widehat{\mathbf p}_0,\widehat{\Delta t}) \leftarrow \arg\max_{\mathbf p_0,\Delta t} J_{\mathrm{UE}}(\mathbf p_0,\Delta t)$, and initialize $\mathcal A \leftarrow \{\widehat{\mathbf p}_0\}$.
\FOR{$g=1,\ldots,G$}
    \STATE Estimate $\widehat{\boldsymbol\gamma} \leftarrow \arg\min_{\boldsymbol\gamma}\|\widetilde{\mathbf y}-\sqrt{P}\mathbf A(\widehat{\mathbf p},\widehat{\Delta t})\boldsymbol\gamma\|^2$.
    \STATE Compute the residual $\mathbf y_{\mathrm{res}} \leftarrow \widetilde{\mathbf y}-\sqrt{P}\mathbf A(\widehat{\mathbf p},\widehat{\Delta t})\widehat{\boldsymbol\gamma}$.
    \STATE Obtain $\widehat{\mathbf p}_g \leftarrow \arg\max_{\mathbf p_g} J_g(\mathbf p_g)$, and update $\mathcal A \leftarrow \mathcal A \cup \{\widehat{\mathbf p}_g\}$.
\ENDFOR
\STATE Form $\widehat{\p}_{(0)}=[\widehat{\p}_0,\ldots,\widehat{\p}_G]$, construct $\mathbf C$, compute its dominant left singular vector $\boldsymbol\lambda$, set $\widehat{\psi}_m \leftarrow \arg(\lambda_m)$, $\forall m=1,\ldots,M$.
\STATE Initialize $\widehat{\beta}_g \leftarrow \frac{1}{M}\sum_{m=1}^M e^{-j\widehat{\psi}_m} C_{m,g}$, $\forall g=1,\ldots,G$.
\FOR{a small fixed number of iterations}
    \STATE Update $\widehat{\boldsymbol\psi}_{(0)}$ and $\widehat{\boldsymbol\beta}_{(0)}$ via (20) and (21), respectively.
\ENDFOR
\FOR{$i=1,\ldots,I_{\max}$}
    \STATE Update $\widehat{\boldsymbol\gamma}_{(i)} \leftarrow \arg\min_{\boldsymbol\gamma}\|\widetilde{\mathbf y}-\sqrt{P}\mathbf A(\widehat{\mathbf p}_{(i-1)},\widehat{\Delta t}_{(i-1)})\boldsymbol\gamma\|^2$.
    \STATE Reconstruct $\mathbf C_{(i)}$ and update $\widehat{\boldsymbol\psi}_{(i)}$ and $\widehat{\boldsymbol\beta}_{(i)}$.
    \STATE Re-estimate $\widehat{\mathbf p}_{(i)}$ using the updated $\widehat{\boldsymbol\gamma}_{(i)}$, $\widehat{\boldsymbol\psi}_{(i)}$, and $\widehat{\boldsymbol\beta}_{(i)}$.
\ENDFOR
\STATE \textbf{Return:} $\widehat{\mathbf p}_{(I_{\max})}$, $\widehat{\Delta t}_{(I_{\max})}$, and $\widehat{\boldsymbol\psi}_{(I_{\max})}$.
\end{algorithmic}
\end{algorithm}

\section{Numerical Results and Discussion}\label{Sec: results}
In this section, we present numerical results for the proposed joint estimator, focusing on joint localization, and mapping performance. Specifically, we evaluate the accuracy of the low complexity multi-stage ML estimator with respect to the derived EFIM-based bounds and examine the impact of RX phase and clock synchronization errors on the coherent-to-noncoherent transition.

\subsection{Simulation Parameters \& Discussion}
%We evaluate the proposed ML estimator via Monte Carlo simulations using the parameters in Table~I, unless stated otherwise. Specifically, $G=2$ SPs are uniformly distributed over $(0,20)$ meters in both axes, and $M=4$ RXs are placed at $\mathbf r_1=[0,0]^{\rm T}$, $\mathbf r_2=[20,0]^{\rm T}$, $\mathbf r_3=[0,20]^{\rm T}$, and $\mathbf r_4=[20,20]^{\rm T}$. Each RX is oriented toward $(10,10)$ meters, and its beamformer $\w_m$ is PEB-optimized as in~\cite{han2025noncoherent_beamforming}. In each realization, $\Delta t\sim\mathcal{N}(0,10^{-8})$, while the RX phase offsets are uniformly drawn from $[-\pi,\pi)$. For the low-complexity ML-based localization and synchronization scheme in Sec.~\ref{Sec: param_est}, the alternating minimization in~\eqref{eq:Jw_phase} is run for $10$ iterations. Results are averaged over $500$ Monte Carlo realizations.

To evaluate the proposed ML estimator, we present Monte Carlo simulation results using the parameters of Table~I unless stated otherwise. The setup considers \(G=2\) SPs randomly distributed over \((0,20)\) meters along both the \(x\)- and \(y\)-axes, and \(M=4\) distributed RXs located at \(\r_1=[0,0]^{\rm T}\), \(\r_2=[20,0]^{\rm T}\), \(\r_3=[0,20]^{\rm T}\), and \(\r_4=[20,20]^{\rm T}\). The RX orientations \(\zeta_m\), \(m=1,\ldots,M\), are set such that each RX points toward \((10,10)\) meters, while the RX beamformers \(\w_m\), \(m=1,\ldots,M\), are PEB-optimized as in~\cite{han2025noncoherent_beamforming}. In each trial, the clock bias is drawn as \(\Delta t\sim\mathcal{N}(0,10^{-8})\), while the RX phase offsets are independently drawn uniformly over \([-\pi,\pi)\). For the low complexity ML-based localization and synchronization scheme of Sec.~\ref{Sec: param_est}, the alternating minimization in~\eqref{eq:Jw_phase} via~\eqref{eq:psi_update}--\eqref{eq:beta_update} is run for \(10\) iterations. All results are averaged over \(500\) Monte Carlo realizations.

\begin{table}[!t]\label{Table 1}
\centering
\caption{Simulation Parameters.}
\begin{tabular}{|c|c|c|c|}
\hline
Parameter & Value & Parameter & Value \\
\hline\hline
$f_c$, $K$ & 20 GHz, 128 & $T, I_{\rm\max}$ & 10,10 \\
\hline
$K$ & 128 & N & 16 \\
\hline
$\Delta f$, $N$ & 120 (kHz), 16 & $\sigma^2$, $P$ & $-80$ (dBm), $10$ (dBm) \\
\hline
\end{tabular}
\end{table}

\begin{figure}[!t]
  \centering
  % Top image (Figure A), no caption
  \includegraphics[width=0.5\textwidth]{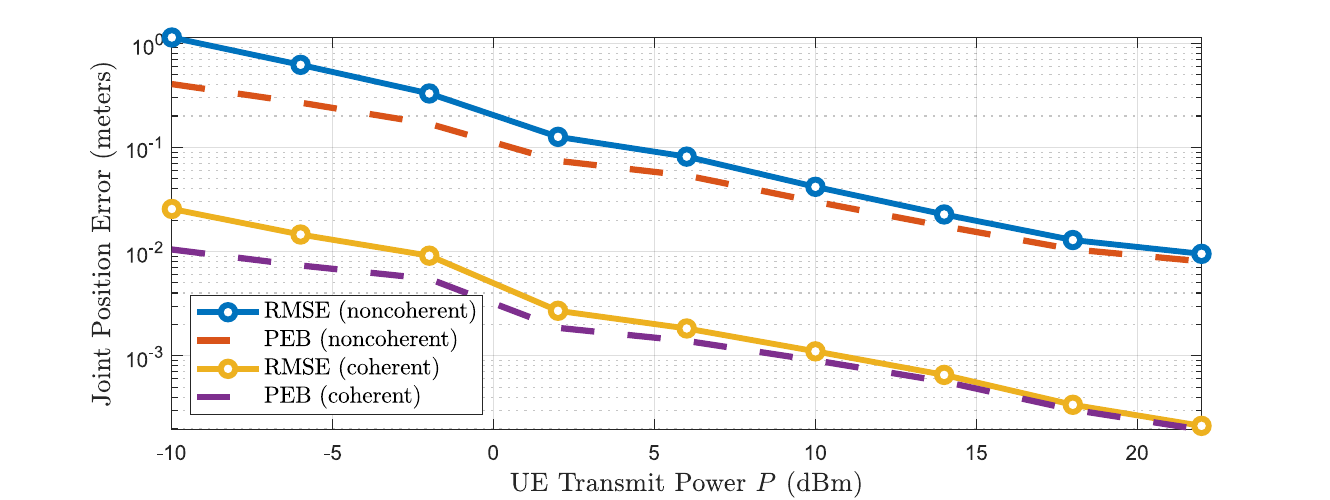}

  	\caption{\small RMSE and PEB of the stacked UE/SP position vector $\p$ versus the UE transmit power for coherent and noncoherent reception, obtained with the proposed low complexity estimator.}
    \vspace{-0.5cm}
  \label{fig: rmse}
\end{figure}

Figure~\ref{fig: rmse} shows the Root Mean Square Error (RMSE) and the corresponding PEB of the stacked UE/SP position vector $\mathbf p$ versus the UE transmit power, for coherent and noncoherent reception under the proposed low-complexity estimator. The figure compares the empirical localization performance with the corresponding estimation-theoretic bound and highlights the gap between the coherent and noncoherent cases. As expected, all curves decrease with increasing transmit power, reflecting the improved quality of the received pilot observations and the resulting increase in localization information. Moreover, coherent reception consistently outperforms noncoherent reception, since common phase alignment across RXs preserves more positioning information than unknown per-RX phase offsets. Finally, the RMSE curves approach their corresponding PEBs at moderate-to-high transmit powers, indicating that the proposed estimator becomes nearly efficient in this regime, while the remaining gap at low powers is mainly due to noise sensitivity and less reliable initialization and refinement. 
%Figure~\ref{fig: rmse} showcases the Root Mean Square Error (RMSE) and the corresponding PEB of the stacked UE/SP position vector \(\p\) as functions of the UE transmit power, comparing coherent and noncoherent reception under the proposed low complexity estimator. In particular, it contrasts the empirical localization performance with the corresponding estimation-theoretic bound and highlights the performance gap between the coherent and noncoherent regimes. As expected, all curves decrease monotonically with increasing transmit power, reflecting the improved quality of the received pilot observations and the resulting increase in localization information. Moreover, coherent reception consistently outperforms noncoherent reception, since common phase alignment across RXs preserves more positioning information than the case with unknown per-RX phase offsets. Finally, the RMSE curves progressively approach their corresponding PEBs at moderate-to-high transmit powers, as the alternating refinement of the position, clock, and phase parameters becomes more reliable and improves all estimates iteratively. This indicates that the proposed estimator becomes nearly efficient in this regime, whereas the remaining gap at lower powers is mainly due to noise sensitivity and the reduced reliability of the initialization and subsequent refinement steps.

\begin{figure}[!t]
  \centering
  % Top image (Figure A), no caption
 \includegraphics[width=0.52\textwidth]{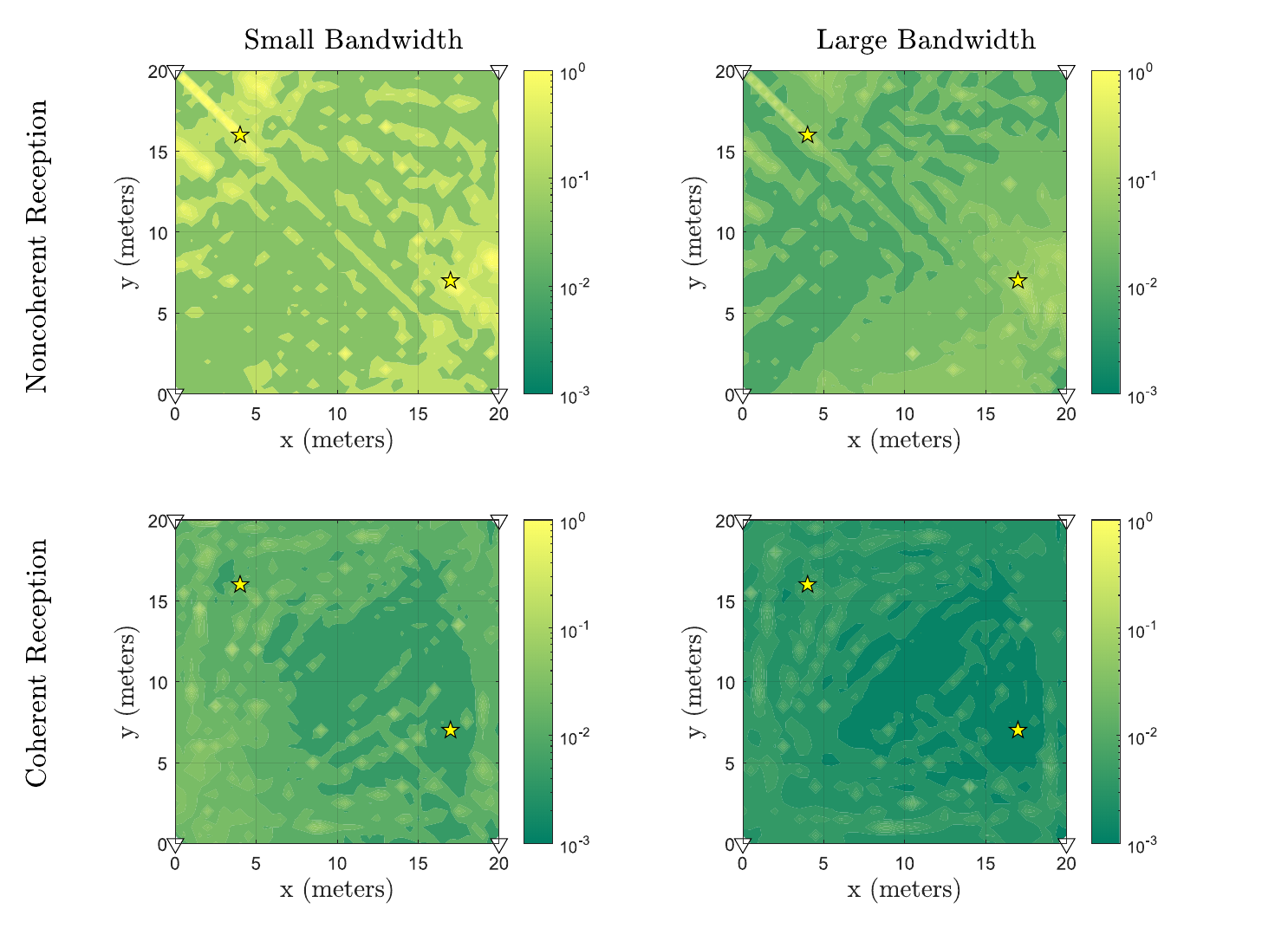}
  	\caption{\small{Heatmaps of the PEB in the vicinity of the RXs for coherent and noncoherent reception under small- and large-bandwidth regimes. At each point in the considered region, the PEB is evaluated for a UE located at that position, while the SPs remain fixed at the starred locations.}}
    \vspace{-0.5cm}
  \label{fig: heatmap}
\end{figure}

Figure~\ref{fig: heatmap} presents PEB heatmaps in the vicinity of the RXs for coherent and noncoherent reception under small- and large-bandwidth regimes, i.e., $K=128$ and $K=1024$ SCs, respectively, for one Monte Carlo realization. For each point in the considered region, the PEB is computed by treating that point as the UE position while keeping the SPs fixed at the starred locations, thereby illustrating the spatial variation of localization accuracy over the service area. It is evident that coherent reception yields consistently lower PEB values than noncoherent reception, confirming the benefit of common phase alignment across the distributed RXs. In addition, increasing the bandwidth significantly improves the localization accuracy in both cases, since the delay-related information becomes sharper and more informative. Finally, the PEB is strongly geometry dependent: lower values are observed in regions where the UE benefits from more favorable multi-view visibility with respect to the distributed RXs and fixed SPs, whereas larger values arise in less informative geometric configurations.

%Figure~\ref{fig: heatmap} showcases PEB heatmaps in the vicinity of the RXs for coherent and noncoherent reception under small- and large-bandwidth regimes (i.e., \(K=128\) and \(K=1024\) SCs, respectively), for one Monte Carlo realization. For each point of the considered region, the PEB is computed by treating that point as the UE position, while keeping the SPs fixed at the starred locations, thereby illustrating the spatial variation of localization accuracy over the service area. It is evident that coherent reception provides systematically lower PEB values than noncoherent reception, confirming the benefit of common phase alignment across the distributed RXs. Additionally, increasing the bandwidth significantly improves the localization accuracy in both cases, since the delay-related information becomes sharper and more informative. Lastly, the PEB is strongly geometry dependent: lower values are observed in regions where the UE benefits from more favorable multi-view visibility with respect to the distributed RXs and the fixed SPs, whereas larger values arise in less informative geometric configurations.

\vspace{-0.2cm}
\section{Conclusions}\label{sec: conclusions}
This paper presented a joint framework for joint localization, synchronization, and mapping in distributed wideband MIMO systems under coherent and noncoherent reception. Tractable CRB/EFIM-based bounds were derived, and a ML formulation with a low complexity multi-stage estimator was developed for joint position, clock-bias, and phase-offset estimation. Numerical results assessed the proposed joint estimator and quantified the impact of RX phase and clock synchronization errors on the coherent-to-noncoherent transition.

\bibliographystyle{IEEEtran}
\bibliography{ms}
\end{document}